\documentclass{lmcs}
\usepackage[T1]{fontenc}
\usepackage{booktabs}
\usepackage{graphicx}
\usepackage{multirow}
\usepackage{siunitx}
\usetikzlibrary{shapes, arrows.meta, positioning}
\usepackage{algorithm}
\usepackage[noend]{algpseudocode}
\usepackage{makecell}
\DeclareRobustCommand\B{\DeclareFontSeriesDefault[rm]{bf}{b}\bfseries}

\newcommand{\CustomFunction}[1]{    \textsc{#1}}

\newcommand{\pt}{\phantom{0}}
\newcommand{\ptt}{\phantom{0}\phantom{0}}
\newcommand{\pttt}{\phantom{0}\phantom{0}\phantom{0}}
\newcommand{\ptttt}{\phantom{0}\phantom{0}\phantom{0}\phantom{0}}
\newcommand\sym[1]{\mathsf{#1}}
\newcommand\ty[1]{\mathit{#1}}


\begin{document}
\title[Augmenting Model-Based Instantiation with Fast Enumeration]{Augmenting Model-Based Instantiation\texorpdfstring{\\}{}with Fast Enumeration}

\author[L.~Kondylidou]{Lydia Kondylidou\lmcsorcid{0009-0001-9875-2627}}[a]
\author[A.~Reynolds]{Andrew Reynolds\lmcsorcid{0000-0002-3529-8682}}[b]
\author[J.~Blanchette]{Jasmin Blanchette\lmcsorcid{0000-0002-8367-0936}}[a]

\address{Ludwig-Maximilians-Universität München, Munich, Germany}
\email{l.kondylidou@lmu.de, jasmin.blanchette@lmu.de}

\address{The University of Iowa, Iowa City, United States}
\email{andrew.j.reynolds@gmail.com}

\begin{abstract}
Satisfiability-modulo-theories solvers rely on various
quantifier instantiation strategies to support first- and higher-order logic.
We introduce MBQI-Enum, an approach that extends model-based quantifier
instantiation (MBQI) with syntax-guided synthesis (SyGuS) techniques. Our
approach targets first-order theories without well-established quantifier
instantiation techniques and higher-order quantifiers that can benefit from
instantiations with $\lambda$-terms. By incorporating a SyGuS enumerator,
our approach generates a broader set of candidate instantiations, including identity
functions and terms containing uninterpreted symbols, thereby improving the
effectiveness of MBQI.
\end{abstract}

\maketitle              \section{Introduction}

Satisfiability-modulo-theories (SMT) solvers combine a Boolean satisfiability
(SAT) solver with decision procedures for interpreted theories. They work by
refutation: They assume the negation of the conjecture as an axiom and try to
establish the unsatisfiability of the input problem. Several SMT
solvers, including Bitwuzla~\cite{bitwuzla}, Boolector~\cite{boolector},
cvc5~\cite{cvc5}, veriT~\cite{verit}, and Z3~\cite{z3}, also support quantifiers
via Skolemization and instantiation. 
With complete instantiation strategies, SMT solvers offer a 
semidecision procedure for first-order logic with theories. SMT has also 
been partly extended to higher-order logic~\cite{cade2019}.

Quantifier instantiation is a technique whereby quantified variables in a
formula are instantiated with ground terms until a contradiction is found or
all necessary instantiations have been generated. Consider the unsatisfiable
axiom $(\forall x.\;\sym{p}\;x) \mathrel\land \lnot\,\sym{p}\;\sym{b}$,
expressed using higher-order syntax. The SAT
solver first finds a model that makes the subformulas
$\forall x.\;\sym{p}\;x$ true and
$\sym{p}\;\sym{b}$ false, taken as black boxes. Then the SMT solver's quantifier
instantiation strategy might heuristically instantiate $x$
with $\sym{a}$, resulting in the formula $(\forall x.\;\sym{p}\;x)
\Longrightarrow \sym{p}\;\sym{a}$, which is conjoined with the axiom. Next, the
SAT solver finds a new model that also makes $\sym{p}\;\sym{a}$ true. At this
point, the instantiation strategy might instantiate $x$ with $\sym{b}$,
resulting in $(\forall x.\;\sym{p}\;x) \Longrightarrow \sym{p}\;\sym{b}$. Since
the SAT solver cannot make $\sym{p}\;\sym{b}$ both true and false at the same
time, the axiom conjoined with the two additional formulas is unsatisfiable at
the SAT level, meaning that the original axiom is unsatisfiable in the SMT
logic.

In the above example, we first instantiated $x$ with $\sym{a}$, then with
$\sym{b}$, following the alphabet. In general, SMT solvers rely on an
instantiation strategy. One successful strategy is model-based quantifier instantiation
(MBQI) \cite{10.1007/978-3-642-02658-4_25}. Briefly, it iteratively refines a candidate model
constructed from the quantifier-free part of the problem. This model guides the
generation of new terms for instantiating quantifiers, reducing the search
space. MBQI is complete for certain fragments and tends to generate small models
for satisfiable problems. But it also has some limitations.
First, MBQI instantiates quantifiers only with terms that denote values in a
theory. In particular, it does not consider the problem's uninterpreted symbols
when creating instantiations, leading it to miss some useful instantiations.
Second, for higher-order problems, MBQI cannot generate function terms that
return an argument, such as the identity $\lambda x.\; x$.

Another instantiation strategy, which addresses these limitations, is
syntax-guided instantiation (SyQI)~\cite{syqi}. SyQI constructs a grammar for each
universally quantified variable according to its type and uses enumerated terms
derived from the grammar as instantiations. Its main weakness is that although
it is model-based like MBQI, it uses a less scalable approach to refining models
that centers around syntactic constraints.

In this article, we propose a new strategy, MBQI-Enum, that combines the strengths
of MBQI and SyQI. Specifically, our strategy augments the set of instantiations
created from the MBQI model with instantiations generated by a
syntax-guided synthesis (SyGuS) grammar. It
incorporates uninterpreted symbols gathered from the problem. For higher-order
problems, it also considers $\lambda$-abstractions as potential instantiations.
In this way, we exploit the fast model-finding capabilities of MBQI and the
diversity of terms considered by SyQI.

Our work shares some similarities with
Preiner et al.\ \cite{tacas2017}, but their approach is limited to selected
first-order theories and does not support higher-order logic.
Our approach is resolutely pragmatic; it does not aim at completeness, which can
be achieved using other instantiation strategies.

As an example where $\lambda$-terms are needed, consider the unsatisfiable
problem consisting of the single axiom $\forall z.\> \exists x{,}\>y.\; z\; x\;
y \not= x$, where $z$ is a variable ranging over binary functions. Running cvc5
with strategies such as MBQI and higher-order E-matching~\cite{cade2019} leads
the solver to give up early. By contrast, with our strategy, cvc5 immediately
finds a contradiction based on the substitution $\{z \mapsto \lambda x{,}\> y.\;
x\}$. Indeed, if we instantiate $z$ with $\lambda x{,}\> y.\; x$ in $z\; x\;
y \not= x$ and $\beta$-reduce, we obtain $x \not= x$.

We implemented MBQI-Enum in cvc5.
Our empirical evaluation finds that the strategy increases the number of solved
problems for a benchmark suite consisting of various first-order SMT-LIB~\cite{smtlib} files
by a noticeable margin. Our approach is especially useful to solve
unsatisfiable problems involving theories without well-established quantifier
instantiation techniques. We can also report substantial gains on higher-order
TPTP~\cite{sutcliffe2017tptp} benchmarks.
The raw evaluation data~\cite{kondylidou_2026_results} and an artifact with
instructions for reproducing the experiments~\cite{kondylidou_2026_artifact}
are publicly available on Zenodo. Our source code is also available online.\footnote{\url{https://github.com/cvc5/cvc5}}

An earlier version of this article was presented at TACAS 2025
\cite{tacas2025}. The present article extends the TACAS paper in several ways.
First, we give more detailed explanations, including new
examples that demonstrate how our strategy handles higher-order formulas
requiring partial function application and
eager Skolemization.
Second, we introduce four new extensions to MBQI-Enum:
\begin{enumerate}
\item Support for \emph{partial function application} allows the grammar to
enumerate curried terms directly, without introducing a $\lambda$-abstraction.

\smallskip
\item \emph{Configurable subsolver timeouts} limit each nested candidate check
to $100$ or $500$\,ms or impose no limit; there is also an option that prohibits
nested MBQI calls entirely, avoiding potential nontermination from recursive
subsolver invocations.

\smallskip
\item A \emph{guess-and-test loop with a progress-aware cache} ensures that
every candidate instantiation is added at most once,
so the strategy always makes progress.

\smallskip
\item \emph{Eager Skolemization} eliminates negatively occurring quantified
formulas before enumeration begins and adds the resulting Skolem symbols to the
SyGuS grammar, giving the enumerator access to witnesses for inner quantifiers.
\end{enumerate}
Finally, we present a new evaluation study analyzing how individual grammar
options affect overall performance.
All evaluation numbers have been updated.

\section{Preliminaries}

Our work rests on the following foundations:\ higher-order logic
(Section~\ref{ssec:higher-order-logic}), SMT with quantifiers
(Section~\ref{ssec:smt-with-quantifiers}), MBQI (Section~\ref{ssec:mbqi}), and SyQI
(Section~\ref{ssec:syqi}).

\subsection{Higher-Order Logic}
\label{ssec:higher-order-logic}

Monomorphic higher-order logic~\cite{andrews2002,Gordon91}, also called
simple type theory~\cite{church1940}, generalizes classical first-order logic
by allowing quantification over functions. The syntax distinguishes between
types and terms. Types~$\tau$ are either base types $\kappa$ or
applications of the function arrow $\rightarrow$ to two types:\
$\tau_1 \to \tau_2$.
The type of Booleans is denoted by $\mathit{o}$.
Following SMT terminology, we also call types \emph{sorts}. A base type is
\emph{interpreted} if its meaning is fixed by a background theory (e.g., the
integers) and \emph{uninterpreted} otherwise.

The term language is based on Church's simply typed $\lambda$-calculus, where
terms $t, e, \dots$ are inductively defined as variables $x$, $y$, $z$, $g$, $h$,
\dots, symbols $\sym{a}$, $\sym{b}$, $\sym{c}$, $\sym{f}$, $\sym{p}, \dots$,
term applications $t \; t'$, and $\lambda$-abstractions
$\lambda x. \; t$, where $x$ is the bound variable and $t$ is the body. A
variable is free in a term if it is not bound by a $\lambda$-abstraction. We let
$\bar{x}$ stand for $x_1,x_2,\dots,x_n$,  where $n \ge 1$. Terms are
syntactically equal modulo $\alpha$-, $\beta$-, and $\eta$-conversion, meaning,
for example, that ($\lambda x.\;x)\;\sym{c}$ is indistinguishable from $\sym{c}$.
The type of a term $t$ is of the form $\tau_1 \to \dots \to
\tau_n \to \tau$, where $\tau_i$ are the argument types and $\tau$
is the result type. If $\tau$ is of type $\mathit{o}$, which is the
distinguished Boolean type, we call $t$ a predicate. A term of type $\mathit{o}$ is called a formula.
A symbol of function type is called a function symbol; a symbol of nonfunction
type is called a constant.

\subsection{SMT with Quantifiers}
\label{ssec:smt-with-quantifiers}

Traditionally, SMT solvers work on problems in first-order logic, but they have
partly been extended to higher-order logic~\cite{cade2019}, and in this article we
consider both first- and higher-order problems. To reason about the satisfiability of 
quantified formulas, SMT solvers typically rely on a combination of Skolemization and
heuristic instantiation. Universal quantifiers occurring negatively can be eliminated by
Skolemization, which replaces them with Skolem symbols; universal
quantifiers occurring positively are instantiated heuristically; and existential
quantifiers are expressed in terms of universal quantifiers using the equivalence $(\exists
x.\;\phi) \Longleftrightarrow (\neg\, \forall x.\>\neg \phi)$. To simplify the
presentation, we will assume that input formulas are in a normal form where
$\forall$ quantifiers all appear in a cluster at the top level, possibly negated---e.g.,
$\lnot\, \forall x, y.\; \sym{p}\; x\; y$.

Let $\mathcal{T}$ be a theory, or combination of theories, over a set of
interpreted symbols, and let $F$ be an \emph{input formula}, or problem, over the
signature of $\mathcal{T}$. To determine the satisfiability of $F$ in
$\mathcal{T}$, typical SMT solvers rely on a \emph{quantifier-free subsolver}
for reasoning about quantifier-free formulas and an \emph{instantiation module}
for reasoning about quantified formulas. The former, which combines a SAT solver
and a specialized solver for the theory $\mathcal{T}$, enumerates potential
models of an abstraction of $F$ in which quantified subformulas are treated as
propositional variables. The SAT solver proposes candidate models for $F$ at the
propositional level---a set $L$ of literals that propositionally satisfies
$F$---whereas the solver for $\mathcal{T}$ checks these models for conflicts.
If all candidate models generate conflicts, $F$ is declared unsatisfiable.
Otherwise, the instantiation module handles the quantified subformulas in $F$ by
generating selected instances of them and adding them to $F$. The added
instances preserve the satisfiability of $F$. Instances with quantifiers will be
possibly instantiated further, whereas those with no quantifiers will be
directly processed by the quantifier-free subsolver.

In the SMT solver's main loop, as presented in Algorithm~\ref{smtloop}, the
solver tries to find a set $L$ of literals whose atoms come from $F$ and that
propositionally satisfies $F$. 
$L$ is partitioned into a set $E$ of quantifier-free literals and two sets of
quantified literals, $Q_\mathrm{p}$ and $Q_\mathrm{n}$.
The set $Q_\mathrm{p}$ consists of formulas of the
form $\forall\bar{x}.\> \phi$, and $Q_\mathrm{n}$ consists of formulas of the
form $\lnot\, \forall\bar{x}.\> \phi$.
The literals in $E$,
together with propositional abstractions of $Q_\mathrm{p}$ and $Q_\mathrm{n}$,
must be $\mathcal{T}$-satisfiable. If the solver is unable to find such a set
$L$, it concludes that $F$ is $\mathcal{T}$-unsatisfiable. 

\begin{algorithm}[t]
    \caption{The main SMT loop}
    \label{smtloop}
    \begin{algorithmic}[1]
        \Function{smt-loop}{$F$} 
            \State find a set of literals $L$ where 
                        \State \hspace{1em}--- $L \models_\mathrm{p} F$, where $L$'s atoms are a subset of $\text{atoms}(F)$
            \State \hspace{1em}--- $L$ can be partitioned into $(E, Q_\mathrm{p}, Q_\mathrm{n})$, where
            \State \hspace{3em}--- $E$ consists of quantifier-free literals             \State \hspace{3em}--- $Q_\mathrm{p}$ consists of universally quantified atoms 
            \State \hspace{3em}--- $Q_\mathrm{n}$ consists of negated universally quantified atoms
            \If{\textrm{no such} $L$ \textrm{exists}} 
                \State \Return \textrm{unsat} 
            \EndIf
            \State $A \gets \Call{instantiation-round}{Q_\mathrm{p}, E} \cup \Call{skolemization-round}{Q_\mathrm{n}}$ 
            \If{$A = \emptyset$} 
                \State \Return \textrm{sat} 
            \Else \State \Return \Call{smt-loop}{$F \cup A$}
            \EndIf
        \EndFunction 
            
        \Function{instantiation-round}{$\{q_1, \dots, q_\mathrm{n}\}, E$} 
            \State $I \gets \emptyset$ 
                \For{\textbf{each} $i \in \{1,\dots, n\}$} 
                    \State $I \gets I \cup \{ q_i \Longrightarrow q_i \sigma \mid \sigma \in \Call{insts}{q_i, E}\}$ 
                \EndFor 
            \State \Return $I$\phantom{$()$}
        \EndFunction 

        \Function{insts}{$q_i, E$} 
            \State \Return a set of substitutions for $q_i$ based on $(q_i, E)$ 
        \EndFunction
        
        \Function{skolemization-round}{$\{\neg q_1, \dots, \neg q_\mathrm{n}\}$}
            \State $K \gets \emptyset$ 
            \For{\textbf{each} $i \in \{1, \dots, n\}$} 
                \State $K \gets K \cup \{ \neg q_i \Longrightarrow \neg q_i \sigma_{k,i} \}$, where $\sigma_{k,i}$ maps to Skolem constants for $q_i$ 
            \EndFor 
            \State \Return $K$ 
        \EndFunction
    \end{algorithmic}
\end{algorithm}  

On the other hand, if a set $L$ of literals is found, new lemmas $A$ are generated
through the instantiation and Skolemization rounds.
In the following, we abuse notation and write $(\forall \bar{x}.\; \phi)\sigma$ to mean $\phi\sigma$,
syntactically conflating quantifier instantiation and substitution.
The instantiation round
generates \emph{instantiation lemmas}---that is, lemmas of the form $q_i
\Longrightarrow q_i\sigma$---from the sets $Q_\mathrm{p}$ and $E$. For each $q_i
\in Q_\mathrm{p}$, a user-selectable \emph{instantiation strategy} computes substitutions $\sigma$ for
every top-level variable in $q_i$ mapping them to terms. The Skolemization round generates
\emph{Skolemization lemmas} from the set $Q_\mathrm{n}$---that is, lemmas of the
form $\neg q_i \Longrightarrow \neg q_i\sigma$, where $\sigma$ instantiates
every top-level variable in $q_i$ with a Skolem constant.

The lemmas are then added to $F$, and the SMT loop is
called recursively. On line~12 of Algorithm~\ref{smtloop}, we assume that the
instantiation strategy denoted by $\CustomFunction{insts}$ is
\emph{model-sound}, meaning that if $\CustomFunction{insts}$ returns an empty
set of substitutions, it indicates that the formula $F$ is
$\mathcal{T}$-satisfiable.

We begin by defining a naive version of the instantiation strategy
$\CustomFunction{insts}$, and then introduce more advanced techniques, including
MBQI and SyQI, followed by our strategy, MBQI-Enum. These strategies can replace
the naive approach to improve the solver's efficiency.

\begin{defi} An instantiation strategy takes as input
a set of quantifier-free literals $E$ and
a quantified formula $q$ of the form $\forall \bar{x}.\>\phi$,
and outputs a set of grounding substitutions $\{\sigma_1, \dots,
\sigma_{m}\}$, where the variables mapped by $\sigma_i$ are exactly the variables
in $\bar{x}$ for each $i \in \{1, \dots, m\}$.
\end{defi}

\begin{exa}
\label{ex:naive-inst}
Let $\sym{a}$ be a constant of type $\ty{Int}$, and let $\sym{p}$ be a function
symbol of type $\ty{Int} \to \ty{Bool}$.
Consider the following input formula $F$
\[ 
    (\forall y.\>\sym{p}\;y) \,\land\,\neg\,\sym{p} \;\sym{a}
\]
where $y$ is a variable of type $\ty{Int}$.
In the SMT loop, the solver finds $L = \{\forall y.\>\sym{p}\;y,
\neg\,\sym{p}\;\sym{a}\}$, which propositionally satisfies $F$, and defines the sets $E
= \{\neg\,\sym{p}\;\sym{a}\}$, $Q_\mathrm{p} = \{\forall y.\>\sym{p} \;y\}$, and
$Q_\mathrm{n} = \emptyset$.
The naive instantiation strategy produces substitutions mapping $y$ to terms
from $E$ of the same type as $y$. For the quantified formula $\forall
y.\;\sym{p}\;y$ in $Q_\mathrm{p}$, we obtain the substitution $\{y \mapsto
\sym{a}\}$.
The instantiation lemma $(\forall y.\> \sym{p} \; y) \Longrightarrow \sym{p} \;
\sym{a}$ is added to $F$. Now, the quantifier-free solver finds a contradiction
involving $\neg\,\sym{p}\;\sym{a}$, $\forall y.\>\sym{p} \;y$, and
$(\forall y.\> \sym{p} \; y) \Longrightarrow \sym{p} \; \sym{a}$,
where quantified subformulas are treated as propositional variables.
\hfill\rule{0.7em}{0.7em}
\end{exa}

The most widely used strategy for quantifier instantiation is 
\emph{E-matching} \cite{10.1007/978-3-540-73595-3_13}.
This is a heuristic and usually incomplete technique that
chooses substitutions by matching ground terms with \emph{patterns}.
In Example~\ref{ex:naive-inst}, the ground term $\sym{p} \;\sym{a}$
matches $\sym{p}\;y$ for substitution $\{y \mapsto \sym{a}\}$, and hence
this substitution is returned by the strategy.
\emph{Conflict-based instantiation}~\cite{6987613} is another incomplete
technique that attempts to find a single instantiation that would induce a
ground conflict, before resorting to E-matching.
\emph{MBQI}~\cite{10.1007/978-3-642-02658-4_25} is a technique for finding
instantiations that refute a candidate model, and is typically run when
E-matching saturates.
This strategy is also able to answer ``$\mathcal{T}$-satisfiable''
when no such instantiation can be found.
\emph{Enumerative instantiation}~\cite{enum} is an
alternative to MBQI that focuses on finding
instantiations over the current set of ground terms that are not entailed
in the current context.
This has similar properties to MBQI but is more
tailored for unsatisfiable instances.

Quantifier instantiation strategies that target
specific theories have also been proposed.
\emph{Counterexample-guided instantiation}~\cite{cegqi}
is complete for specific theories with quantifiers that
admit quantifier elimination, such as linear arithmetic and bit vectors.
\emph{SyQI}~\cite{syqi} is a more general purpose
strategy that uses syntax-guided synthesis for enumerating instantiations
and is effective for theories that otherwise do not have well-established
instantiation strategies.

\subsection{MBQI}
\label{ssec:mbqi}

MBQI iteratively refines a candidate model $M$ constructed from the quantifier-free
part of the problem. As shown in Algorithm~\ref{insts_mbqi}, the strategy
replaces symbols in the body $\phi$ of the quantified formula with their
interpretation in $M$. If $\neg\,\phi^M$ is $\mathcal{T}$-satisfiable, this means that
a model $M'$ exists, and the strategy returns the substitution
$\{y_1 \mapsto y_1^{M'}{,}\; {\dots,}\; y_n \mapsto y_n^{M'}\}$,
where $y_i^{M'}$ is a term representing the value of $y_i$ in $M'$.
For interpreted sorts, this is a concrete value (e.g., an integer like $0$ or $1$).
For uninterpreted sorts, MBQI instead returns a representative term from the
domain~\cite{10.1007/978-3-642-02658-4_25}.

\begin{algorithm}[h]
    \caption{The MBQI strategy}
    \label{insts_mbqi}
    \begin{algorithmic}[1]
    \Function{insts\_mbqi}{$q, E$} 
        \State \textbf{assume} $q$ is $\forall y_1, \dots, y_n.\>\phi$ 
        \State \textbf{let} $M$ be a model of $E$
        \If{$\neg\,\phi^M$ is unsatisfiable} 
            \State \Return $\emptyset$  
        \EndIf
        \State \textbf{let} $M'$ be a model of $\neg\,\phi^M$
        \State \Return $\{\{y_1 \mapsto y_1^{M'}\!{,}\; {\dots,}\; y_n \mapsto y_n^{M'}\}\}$
    \EndFunction 
    \end{algorithmic}
\end{algorithm}

\begin{exa} 
    Let $\sym{a} : \ty{Int}$ and $\sym{p} : \ty{Int} \to \ty{Bool}$. Let $F$ be
    the input formula
    \[
        (\forall y.\; \sym{p}\;y) \mathrel\land 0 \mathbin< \sym{a} \mathbin< 2 \mathrel\land \neg\,\sym{p}\;\sym{a}
    \]
    where $y : \ty{Int}$.
    In the SMT loop, the solver finds $L = \{\forall y.\;\sym{p}\;y,\; 0 < \sym{a} < 2,\; \neg\,\sym{p}\;\sym{a}\}$,
    which propositionally satisfies $F$, and $L$ is partitioned into
    \begin{align*}
    E & = \{0 < \sym{a} < 2{,}\; \neg\,\sym{p}\;\sym{a}\} &
    Q_\mathrm{p} & = \{\forall y.\> \sym{p}\;y\} &
    Q_\mathrm{n} & = \emptyset
    \end{align*}
        MBQI builds a model $M$ from $E$; assume $\sym{a}^M = 1$ and
    $\sym{p}^M = \lambda x.\;x \not= 1$. (We abuse notation by denoting values
    using $\lambda$-terms.)
    MBQI then considers the negation of the body
    of the quantified formula in $Q_\mathrm{p}$ under the interpretation $M$,
    which is $\neg\,(\lambda x.\;x \not= 1)\;y$, which simplifies to $y=1$ and
    has a model $M'$ where $y^{M'} = 1$.
    Thus, MBQI generates the substitution $\{y \mapsto 1\}$, from which the
    instantiation lemma $(\forall y.\> \sym{p}\;y) \Longrightarrow
    \sym{p}\;1$ is constructed and added to $F$. Now, the quantifier-free
    solver finds a contradiction.
\hfill\rule{0.7em}{0.7em}
\end{exa}

\begin{exa}
    Let $\sym{f} : \ty{Int} \to \ty{Int}$. Let $F$ be the
    higher-order formula
    \[
        \forall x{,}\>y.\>y\;x \not= y\;(\sym{f}\;x)
    \] 
    where $x : \ty{Int}$ and $y : \ty{Int} \to \ty{Int}$. The solver finds
    $L = \{\forall x{,}\> y.\;y\;x \not= y\;(\sym{f}\;x)\}$, which propositionally
    satisfies $F$, and $L$ is partitioned
    into sets
    \begin{align*}
      E & = \emptyset &
      Q_\mathrm{p} & = \{\forall x{,}\>y.\;y\;x \not=
    y\;(\sym{f}\;x)\} &
      Q_\mathrm{n} & = \emptyset
    \end{align*}
    MBQI constructs a model
    $M$ for $E$ such that $\sym{f}^M = \lambda z.\;0$. It then considers
    the negation of the body of the quantified formula in $Q_\mathrm{p}$ under the
    interpretation $M$. This is $\neg\,y\;x \not= y\;((\lambda z.\;0)\;x)$,
    which simplifies to $y\;x = y\;0$ and has a model $M'$ where $x^{M'} = 0$
    and $y^{M'} = \lambda z.\;0$. Thus, it generates the substitution $\{x
    \mapsto 0{,}\; y \mapsto \lambda z.\;0\}$ based on the candidate model. Now, the
    quantifier-free solver finds a contradiction. Indeed, if we instantiate
    $x$ and $y$ with this substitution and $\beta$-reduce, we obtain $0 \not= 0$.
\hfill\rule{0.7em}{0.7em}
\end{exa}

\subsection{SyQI}
\label{ssec:syqi}

SyQI uses SyGuS to choose instantiation terms. It aims to
synthesize a term $t$ for a variable $x$ in a given formula $\forall x.\>
\sym{p}\;x$ such that $\neg\,\sym{p}\;t$ holds. Each quantified variable is
associated with a SyGuS grammar.
The main advantage of SyQI is that, unlike counterexample-guided instantiation, it does not
require theory-specific quantifier instantiation procedures. The only parts that
depend on the theory are the grammar and the $\mathcal{T}$-satisfiability check for
the generated instances.

\begin{exa}     The present example is borrowed from Niemetz et al.~\cite{syqi}. Let $\sym{a},
    \sym{b} : \ty{Int}$. Let $F$ be the input formula
    \[
        \forall y.\> y \cdot y \neq \sym{a} \cdot \sym{a} + \sym{b} \cdot \sym{b} + 2 \cdot \sym{a} \cdot \sym{b}
    \]
    where $y : \ty{Int}$.
    The solver finds $L = \{\forall y.\> y \cdot y \neq \sym{a} \cdot \sym{a} + \sym{b} \cdot \sym{b} + 2 \cdot \sym{a} \cdot \sym{b}\}$,
    which propositionally satisfies $F$, and $L$ is partitioned into
    \begin{align*}
    E & = \emptyset &
    Q_\mathrm{p} & = \{\forall y.\> y \cdot y \neq \sym{a} \cdot \sym{a} + \sym{b} \cdot \sym{b} + 2
    \cdot \sym{a} \cdot \sym{b}\} &
    Q_\mathrm{n} & = \emptyset
    \end{align*}
    SyQI first constructs the grammar for $y$, which considers
    ground terms that occur in $Q_\mathrm{p}$. The grammar is
        \[
        g_1 ::= 0 \mid 1 \mid g_1 + g_1 \mid g_1 - g_1 \mid 2 \mid \sym{a} \mid \sym{b}
    \]
        In successive iterations, SyQI generates substitutions $\{y \mapsto 0\}$, $\{y
    \mapsto \sym{a}\}$, $\{y \mapsto \sym{b}\}$, and $\{y \mapsto \sym{a}+\sym{b}\}$
    by mapping $y$ to
    ground terms from the grammar. Based on the substitution $\{y \mapsto
    \sym{a}+\sym{b}\}$, the quantifier-free solver finds a contradiction.
\hfill\rule{0.7em}{0.7em}
\end{exa}

\section{The Method}
\label{section:method}

The core idea behind our new instantiation strategy, MBQI-Enum, is to integrate
a SyGuS enumerator within MBQI, thereby enabling the generation of a broader
set of candidate instantiations for quantified variables.

\subsection{Instantiation Strategy}

Instead of restricting instantiations to ground terms derived from the
current MBQI model, our strategy uses a SyGuS grammar to produce additional
candidate instantiations. This grammar is not limited to ground terms with
the types of the quantified variables; rather, it incorporates
uninterpreted symbols gathered from the entire formula. As a result, it
generates a more extensive and comprehensive language of terms.

Before instantiation, the strategy applies eager Skolemization to formulas in
$Q_\mathrm{n}$. Recall that Skolemization replaces a negatively occurring
quantified variable $x$ with a fresh Skolem symbol. These fresh Skolem
symbols are then added to the set $S$ of symbols used to construct the SyGuS
grammar, provided that $\mathit{syms\_global}$ is enabled.

The motivation is that negatively occurring quantifiers in $Q_\mathrm{n}$ encode
existential witnesses: Their Skolem symbols represent values that
satisfy the negated formula. By incorporating these symbols into the
grammar, the enumerator can generate candidate instantiations for
formulas in $Q_\mathrm{p}$ that are structurally related to those witnesses. Without this step,
the grammar for a positively occurring variable might be built from an empty or
very sparse symbol set, making it impossible to enumerate the instantiation
needed to close the proof. This eager Skolemization is applied before grammar
construction, independently of the Skolemization-round lemmas added by
Algorithm~\ref{smtloop}. Example~\ref{ex:set557} illustrates how eager
Skolemization introduces a Skolem function that becomes the key building block
for the required instantiation.

For each universally quantified variable occurring positively in a formula, our
strategy performs iterative term enumeration. It generates candidate
substitutions from the extended grammar and tests each enumerated term within
the formula. For each enumerated term, the strategy tries to apply it as an
instantiation for the quantified variable. For higher-order problems, it also
considers $\lambda$-abstractions as candidate instantiations. If the strategy
produces a useless instance according to the current model, it continues to the
next candidate until a suitable instantiation is found or all possibilities are
exhausted.

\looseness=-1
When none of the candidate instantiations derived from the SyGuS enumeration
succeeds, MBQI-Enum reverts to the original MBQI model-derived instantiation.
This fallback mechanism ensures that our strategy can in principle solve any
problem solvable by MBQI.

Our initial motivation for developing MBQI-Enum was to increase cvc5's success
rate on higher-order problems. Nevertheless, incorporating uninterpreted
symbols gathered from the entire formula extends our approach's
applicability to first-order problems using various SMT theories.

\begin{algorithm}[t]
    \caption{The MBQI-Enum strategy}
    \label{insts_mbqi_enum}
    \begin{algorithmic}[1]
    \Function{insts\_mbqi\_enum}{$q, E$}
        \State \textbf{assume} $q$ is $\forall y_1, \dots, y_n.\>\phi$ 
        \State \textbf{let} $\mathrm{\Sigma} \gets \Call{insts\_mbqi}{q, E}$ 
        \If{$\mathrm{\Sigma} = \emptyset$}
            \State \Return $\emptyset$
        \Else
            \State \textbf{let} $\sigma$ be some element of $\mathrm{\Sigma}$
            \For{\textbf{each} $i \in \{1, \dots, n\}$}
                \State \textbf{let} $G_i \gets \Call{choose\_grammar}{q, y_i}$
                \For{\textbf{each} $j \in \{1, 2, \dots\}$}
                    \State \textbf{let} $e \gets \Call{get\_enum\_term}{G_i, j}$
                    \If{$e$ does not exist}
                        \State \textbf{break}
                    \EndIf
                    \State $\sigma' \gets \sigma [ y_i \mapsto e ]$
                    \If{$\neg\, \phi\sigma'$ is sat}
                        \State $\sigma \gets \sigma'$
                        \State \textbf{break}
                    \EndIf
                \EndFor
            \EndFor
            \State \Return $\sigma$\phantom{$()$}
        \EndIf
    \EndFunction 
    \Function{choose\_grammar}{$q, y_i$} 
        \State \textbf{let} $F$ be the original input formula
        \State \textbf{let} $S \gets \emptyset$
        \If{option\_syms\_global} 
            \State $S \gets S \cup \text{symbols}(F)$
        \EndIf 
        \If{option\_syms\_local} 
            \State $S \gets S \cup \text{symbols}(q)$ 
        \EndIf 
        \If{option\_ext\_vars} 
            \State $S \gets S \cup \{y_j \mid j \neq i \text{ and } y_j \text{ has an uninterpreted sort}\}$
        \EndIf 
        \State \Return grammar that generates terms of the same sort as $y_i$ over symbols in $S$
    \EndFunction
    \end{algorithmic}
\end{algorithm}

Our MBQI-Enum strategy is presented in Algorithm~\ref{insts_mbqi_enum}.
It starts by invoking MBQI to obtain a set of substitutions
$\mathrm{\Sigma}$. If $\mathrm{\Sigma}$ is empty, the strategy
immediately returns an empty
set, indicating that no valid instantiation could be found. Otherwise, it 
chooses one substitution $\sigma$ from $\mathrm{\Sigma}$ and postprocesses it 
using the SyGuS enumerator.

The strategy then iterates over the quantified variables $y_i$ in the formula
$q$ to instantiate. For each variable, it constructs a grammar $G_i$ used to
guide the enumeration of candidate terms for substituting $y_i$. The enumeration
starts by generating terms from $G_i$ in a sequential manner. For each term~$e$,
the strategy creates a new substitution $\sigma'$ by mapping $y_i$ to $e$ in the
current substitution $\sigma$. It then checks whether the negation of the body
$\phi$ under $\sigma'$ is $\mathcal{T}$-satisfiable. This check
serves to maintain the invariant that the
negation of the body of the quantified formula, after applying the current
substitution, remains $\mathcal{T}$-satisfiable.
In other words, we want to
ensure that the generated instantiation refutes the current model
(cf.\ line 6 of Algorithm~\ref{insts_mbqi}).
If it does, $\sigma$ is updated to $\sigma'$, and the strategy moves on to the
next variable. Once all variables have been considered, the strategy returns the
refined substitution $\sigma$.

\subsection{Choice of Grammar}

Term enumeration is based on a SyGuS grammar. Choosing an appropriate grammar
for each quantified variable $y_i$ is crucial for selecting suitable
instantiations. 
A grammar $G$ is a triple $(g_0, N, R_G)$, where $g_0$ is the initial symbol,
$N$ is a set of nonterminal symbols with $g_0 \in N$, and $R_G$ is a set of
production rules. Each rule has the form $g ::= t$, where $g \in N$ and $t$ is a
term built from a set $S$ of symbols, nonterminals in $N$, free variables, and
symbols from the signature of a background theory $\mathcal{T}$. The symbols in
$S$, along with the free variables and the theory symbols from $\mathcal{T}$,
act as terminal symbols in the grammar. Each grammar generates terms whose type
matches the return type of $y_i$.
Our strategy builds the set $S$ of symbols based on three Boolean
options:\ $\mathit{syms\_global}$, $\mathit{ext\_vars}$, and
$\mathit{syms\_local}$. These options specify which symbols from the input formula $F$
will be included when constructing the SyGuS grammar.

If no options are enabled, the set $S$ is empty.
If $\mathit{syms\_global}$ is enabled, all symbols from the entire
input formula $F$ are contained in $S$. If $\mathit{ext\_vars}$ is enabled, $S$ is
augmented with the bound variables from the formula $q$ whose type is an
uninterpreted sort. Finally, if $\mathit{syms\_local}$ is enabled, the set $S$ also
contains symbols specifically from $q$. Based on these settings, our
approach constructs a grammar that generates terms over the symbols in $S$,
while ensuring that these terms are well-typed with respect to
$y_i$'s type.

For higher-order variables, the grammars include rules for generating
$\lambda$-abstractions. In this case, the initial symbol $g_0$ expands to
$\lambda$-terms. 
The variables bound by these $\lambda$-abstractions are considered terminal symbols
of the grammar that generates the abstraction's body. For example, for a
function variable whose arity is $n$ and whose arguments are of the same base
type as its return type, we add grammar rules of the forms
\begin{align*}
    g_0 & ::= \lambda x_1, \dots, x_n.\; g_1 &
    g_1 & ::= x_1 \mid \cdots \mid x_n
\end{align*}
Moreover, there will be additional rules for $g_1$ and possibly
for some of the grammar's other nonterminal symbols.
This ensures that any $\lambda$ instantiations are formed by enumerating the
body $g_1$ over the bound variables $x_1, \dots, x_n$.

\subsection{Partial Function Application} 
To further increase the search space of candidate instantiations, our grammar
also supports partial application of function symbols. Rather than
restricting enumeration to fully applied functions, we allow generating terms
where a function of arity $n$ is applied to fewer than $n$ arguments, provided
that the resulting term is well typed and compatible with the expected type of the
quantified variable.

Concretely, suppose $\sym{f}$ is a function symbol of arity $n$ included in the
symbol set $S$ and $g_1, \dots, g_n$ are nonterminal symbols representing
subterms generated recursively by the grammar. Partial application then
introduces productions of the form
\[
g ::= \sym{f}\,g_1\, \ldots\, g_m
\quad\text{for } m \in \{1, \dots, n - 1\}
\]
where $g$ is the nonterminal for the type of the resulting term and
only the first $m$ arguments are applied. The resulting term is itself a
function over the remaining arguments. For example, if $\sym{f} : \ty{Int} \to \ty{Int} \to \ty{Bool}$, then $\sym{f}\,5$ is partially applied and has type
$\ty{Int} \to \ty{Bool}$.
Since the grammar has typed nonterminals for all intermediate types, a partially
applied function symbol such as $\sym{f}\,5$ can also appear as an \emph{argument} to another
symbol. For example, if $\sym{g} : (\ty{Int} \to \ty{Bool}) \to \ty{Bool}$
is in $S$, then $\sym{g}\;(\sym{f}\,5)$ is a valid grammar term, generated by
applying $\sym{g}$ to the nonterminal for type $\ty{Int} \to \ty{Bool}$, which
generates $\sym{f}\,5$.

Partial application makes it possible to concisely represent some terms.
Without partial application, an equivalent result can sometimes be achieved using
a $\lambda$-abstraction---e.g.,
$y : \ty{Int} \to \ty{Bool}$ can be instantiated with
$\lambda x.\; \sym{f}\;0\;x$. Partial application allows the
grammar to produce $\sym{f}\;0$ directly as a term of type $\ty{Int} \to
\ty{Bool}$, without introducing a $\lambda$-binder. These two forms are
$\eta$-equivalent, but the grammar enumerates syntactic terms, not equivalence
classes. Partial application therefore complements
$\lambda$-abstraction by making curried function values directly enumerable as
grammar terms.

The partial application productions are included alongside standard
full-application rules, enabling the grammar to generate a wider variety of
higher-order terms without enforcing a normal form such as $\eta$-long
$\beta$-normal form.

\subsection{Examples}

We begin with an example that MBQI cannot solve but that SyQI can, and then continue with
three examples that MBQI or SyQI cannot solve but MBQI-Enum
can, followed by an example that illustrates partial application.

\begin{exa}     Let $\sym{a}: \ty{Int}$ and $\sym{p} : \ty{Int} \to \ty{Bool}$. Let $F$ be
    the input formula
    \[
        (\forall y.\>\neg\,\sym{p}\;(y\;\sym{a})) \land \sym{p}\;\sym{a}
    \] 
    where $y: \ty{Int} \to \ty{Int}$. The solver finds $L = \{\forall
    y.\>\neg\,\sym{p}\;(y\;\sym{a}), \sym{p}\;\sym{a}\}$, which propositionally
    satisfies $F$, and $L$ is partitioned into
    \begin{align*}
        E & = \{\sym{p}\;\sym{a}\} &
        Q_\mathrm{p} & = \{\forall y.\>\neg\,\sym{p}\;(y\;\sym{a})\} &
        Q_\mathrm{n} & = \emptyset
    \end{align*}
        MBQI generates substitutions such as $\{y \mapsto \lambda x.\; 0\}$ and $\{y
    \mapsto \lambda x.\; 1\}$. As a result, the solver does not
    terminate. 
        By contrast, MBQI-Enum augments these instantiations based on enumeration.
    On the first iteration of the SMT loop, MBQI-Enum considers the set
    $\mathrm{\Sigma} = \{\{y \mapsto \lambda x.\; 0\}\}$ consisting of the first
    substitution generated by MBQI. MBQI-Enum first constructs a grammar for
    $y$. The set of symbols $S$ is empty. The grammar is
        \begin{align*}
            g_0 & ::= \lambda x.\; g_1 \\
            g_1 & ::= x \mid 0 \mid 1 \mid g_1 + g_1 \mid g_1 - g_1
    \end{align*}
        Next, MBQI-Enum enumerates terms derived from the grammar and creates the
    substitution $\sigma' = \{y \mapsto \lambda x.\; x\}$ by updating $\sigma$
    with the enumerated term $\lambda x.\; x$ from the grammar. The strategy
    then checks whether the negation of the body of the quantified formula after
    applying $\sigma'$ is $\mathcal{T}$-satisfiable. Indeed, if we instantiate
    $y$ with $\lambda x.\; x$ and $\beta$-reduce, we obtain $\sym{p}\;\sym{a}$,
    which is $\mathcal{T}$-satisfiable. The substitution $\sigma$ is then updated
    to $\{y \mapsto \lambda x.\; x\}$ and returned.
        Back in the SMT loop, the instantiation lemma $(\forall
    y.\>\neg\,\sym{p}\;(y\;\sym{a}))\Longrightarrow \neg\,\sym{p}\;\sym{a}$ is
    added to $F$. Now, the quantifier-free solver finds a contradiction.
    
    In this example, MBQI-Enum was able to terminate in the first iteration,
    since it found a substitution for $y$ that immediately leads to a
    refutation, whereas MBQI considers a repeating pattern of instantiations
    that goes on forever.

    Another useful candidate substitution would have been $\{y \mapsto \lambda
    x.\;\sym{a}\}$. With $\mathit{syms\_local}$ or $\mathit{syms\_global}$
    enabled, $\sym{a}$ would belong to $S$ and MBQI-Enum could have found this
    substitution as well.
\hfill\rule{0.7em}{0.7em}
\end{exa}

In an informal, preliminary evaluation on higher-order TPTP benchmarks,
we determined that the most
successful configuration enables
$\mathit{syms\_global}$, $\mathit{syms\_local}$, and $\mathit{ext\_vars}$.
The following examples are based on this configuration.

\begin{exa}     Let $\sym{p} : \ty{Int} \to \ty{Bool}$ and $\sym{f}: \ty{Int} \to
    \ty{Int}$. Let $F$ be the input formula
    \[
        \forall y.\> \neg\,\forall z.\> \neg\,\sym{p}\;(y\;z) \lor \sym{p}\;(\sym{f}\;z)
    \] 
    where $y: \ty{Int} \to \ty{Int}$ and $z: \ty{Int}$. The solver finds $L =
    \{\forall y.\> \neg\,\forall z.\> \neg\,\sym{p}\;(y\;z) \lor
    \sym{p}\;(\sym{f}\;z)\}$, and $L$ is partitioned into
    \begin{align*}
        E & = \emptyset &
        Q_\mathrm{p} & = \{\forall y.\> \neg\,\forall z.\> \neg\,\sym{p}\;(y\;z) \lor \sym{p}\;(\sym{f}\;z)\} &
        Q_\mathrm{n} & = \emptyset
    \end{align*}
        MBQI generates substitutions such as $\{y \mapsto \lambda x.\; 0\}, \{y
    \mapsto \lambda x.\; 1\}, \dots$, and the solver goes on forever. 
        By contrast, MBQI-Enum adds the first substitution generated by MBQI, $\{y
    \mapsto \lambda x.\; 0\}$, to the set $\mathrm{\Sigma}$ and proceeds to
    postprocess it. Our strategy first constructs a grammar for $y$ using the
    symbols from $q$. The set of symbols used is $S = \{\sym{f},
    \sym{p}\}$. The grammar is
        \begin{align*} 
        g_0 & ::= \lambda x.\; g_1 \\
        g_1 & ::= x \mid \sym{f} \; g_1 \mid 0 \mid 1 \mid g_1 + g_1 \mid g_1 - g_1
    \end{align*}

    In the first iteration, MBQI-Enum generates the substitution $\sigma = \{y
    \mapsto \lambda x.\; x\}$. The instantiation lemma  
    $(\forall y.\>\neg\,\forall z.\> \neg\,\sym{p}\;(y\;z) \lor
    \sym{p}\;(\sym{f}\;z)) \Longrightarrow \neg\,\forall z.\> \neg\,\sym{p}\;z
    \lor \sym{p}\;(\sym{f}\;z)$ is added to $F$. 
        The updated set $L$ is now partitioned into
    \begin{align*}
    E & = \emptyset &
    Q_\mathrm{p} & = \{\forall y.\> \neg\,\forall z.\> \neg\,\sym{p}\;(y\;z) \lor \sym{p}\;(\sym{f}\;z)\} &
    Q_\mathrm{n} & = \{\neg\,\forall z.\> \neg\,\sym{p}\;z \lor \sym{p}\;(\sym{f}\;z)\}
    \end{align*}
        Next, the quantifier in $Q_\mathrm{n}$ is Skolemized. The Skolemization
    lemma $(\neg\,\forall z.\> \neg\,\sym{p}\;z \lor \sym{p}\;(\sym{f}\;z))
    \Longrightarrow \sym{p}\;\sym{sk}_1 \land
    \neg\,\sym{p}\;(\sym{f}\;\sym{sk}_1)$ is added to $F$. As a result, the set
    $E$ is updated to $\{\sym{p}\;\sym{sk}_1,
    \neg\,\sym{p}\;(\sym{f}\;\sym{sk}_1)\}$.

    In a later iteration, the substitution $\sigma$ is modified to $\{y \mapsto
    \lambda x.\; \sym{f}\;x\}$, incorporating the enumerated term $\lambda x.\;
    \sym{f}\;x$ from the grammar. The instantiation lemma $(\forall y.\>
    \neg\,\forall z.\> \neg\,\sym{p}\;(y\;z) \lor \sym{p}\;(\sym{f}\;z))
    \Longrightarrow \neg\,\forall z.\> \neg\,\sym{p}\;(\sym{f}\;z) \lor
    \sym{p}\;(\sym{f}\;z)$ is then added to $F$. After Skolemization, the set
    $E$ is augmented with $\{\sym{p}\;(\sym{f}\; \sym{sk}_2),
    \neg\,\sym{p}\;(\sym{f}\;\sym{sk}_2)\}$. The quantifier-free solver finds a
    contradiction. Indeed, if we instantiate $y$ with $\lambda x.\; \sym{f}\;x$
    in $F$, $\beta$-reduce, and Skolemize $z$, we obtain
    $\sym{p}\;(\sym{f}\;\sym{sk}_2) \land \neg\,\sym{p}\;(\sym{f}\;\sym{sk}_2)$.

    In this example, our strategy terminates after a few iterations, whereas
    MBQI would run forever. 
\hfill\rule{0.7em}{0.7em}
\end{exa}

\begin{exa}     \label{ex:set557}
                    Let $u$ be an uninterpreted sort. Let $F$ be the input formula
    \[
        \neg\,\forall g.\>\neg\,\forall h.\>\neg\,\forall x.\;g\;x \not= h
    \] 
    where $g: u \to u \to \ty{Bool}$, $h: u \to \ty{Bool}$, and $x: u$.
    The solver finds $L = \{\neg\,\forall g.\>\neg\,\forall h.\>\neg\,\forall x.\allowbreak\;g\;x \not= h\}$,
    which is partitioned into
    \begin{align*}
        E & = \emptyset &
        Q_\mathrm{p} & = \emptyset &
        Q_\mathrm{n} & = \{\neg\,\forall g.\>\neg\,\forall h.\>\neg\,\forall x.\;g\;x \neq h\}
    \end{align*}
        MBQI generates substitutions such as $\{h \mapsto \lambda y.\; t = y\}$,
    where $t$ is a ground term. As a result, the solver gives up early.
        By contrast, MBQI-Enum adds the substitution generated by MBQI, $\{h \mapsto
    \lambda y.\; t = y\}$, to the set $\mathrm{\Sigma}$ and proceeds to postprocess
    it. The quantifiers in $Q_\mathrm{n}$ are first Skolemized. The
    Skolemization lemma
    \begin{align*}
        &(\neg\,\forall g.\>\neg\,\forall h.\>\neg\,\forall x.\;g\;x \not= h)
        \Longrightarrow \forall h.\>\neg\,\forall x.\;\sym{sk_1}\;x \not= h
    \end{align*}
    is added to $F$. As a result, the set $Q_\mathrm{p}$ is updated to
    $\{\forall h.\>\neg\,\forall x.\;\sym{sk_1}\;x \not= h\}$. The set of
    symbols $S$ is augmented with $\{\sym{sk_1}\}$.

    Next, our strategy proceeds to construct a grammar for $h$. The set of
    symbols used is $S = \{\sym{sk_1}\}$. The grammar is
        \begin{align*} 
        g_0 & ::= \lambda y.\; g_1 \\
        g_1 & ::= \sym{true} \mid \sym{false} \mid g_2 = g_2 \mid \sym{sk_1}\;g_2\;g_2 \mid g_3 = g_3 \mid \neg\, g_1 \mid g_1 \land g_1 \\
        g_2 & ::= y \\
        g_3 & ::= \sym{sk_1}
    \end{align*}

    MBQI-Enum generates the substitution $\sigma = \{h \mapsto \lambda y.\;
    \neg\,\sym{sk_1}\;y\;y\}$. The instantiation lemma  
    \begin{align*}
        &(\forall h.\>\neg\,\forall x.\;\sym{sk_1}\;x \not= h)
        \Longrightarrow
        (\neg\,\forall x.\;\sym{sk_1}\;x \not= \lambda y.\;\neg\,\sym{sk_1}\;y\;y)
    \end{align*}
    is added to $F$. 
        The updated set $L$ is now partitioned into
    \[
    \begin{gathered}
        E = \emptyset \qquad Q_\mathrm{p} = \{\forall h.\>\neg\,\forall x.\;\sym{sk_1}\;x \not= h\} \\
        Q_\mathrm{n} = \{\neg\,\forall g.\>\neg\,\forall h.\>\neg\,\forall x.\;g\;x \neq h,\;
        \neg\,\forall x.\;\sym{sk_1}\;x \neq \lambda y.\;\neg\,\sym{sk_1}\;y\;y\}
    \end{gathered}
    \]

    Next, the quantified formula $\neg\,\forall x.\;\sym{sk_1}\;x \not=
    \lambda y.\;\neg\,\sym{sk_1}\;y\;y$ in $Q_\mathrm{n}$ is Skolemized. The
    Skolemization lemma 
    \begin{align*}
        &(\neg\,\forall x.\;\sym{sk_1}\;x \not= \lambda y.\;\neg\,\sym{sk_1}\;y\;y) 
        \Longrightarrow 
        \sym{sk_1}\;\sym{sk_2} = \lambda y.\;\neg\,\sym{sk_1}\;y\;y
    \end{align*}
    is added to $F$. As a result, the set $E$ is updated to
    $\{\sym{sk_1}\;\sym{sk_2} = \lambda y.\;\neg\,\sym{sk_1}\;y\;y\}$.

    The formula in $E$ is then processed, and the $\lambda$-abstraction is
    eliminated using lazy $\lambda$-lifting. The lemma 
    \[\forall y.\; \sym{pr}\;y = (\lambda y.\;\neg\,\sym{sk_1}\;y\;y)\;y\]
    where $\sym{pr}$ is a fresh symbol of type $u \to \ty{Bool}$ that stands
    for the $\lambda$-abstraction, is added to
    the solver. After $\beta$-reduction, the set $Q_\mathrm{p}$ is updated to
    $\{\forall h.\>\neg\,\forall x.\;\sym{sk_1}\;x \not= h, \forall y.\>
    \neg\,\sym{sk_1}\;y\;y = \sym{pr}\;y\}$. 

    Finally, E-matching matches the patterns of the added lemmas against terms
    already present in the equivalence classes maintained by the SMT solver and
    constructs the substitution $\{y \mapsto \sym{sk_2}\}$. The instantiation
    lemma 
    \begin{align*}
        &(\forall y.\; \sym{sk_1}\;y\;y \not= \sym{pr}\;y)
        \Longrightarrow
        \sym{sk_1}\;\sym{sk_2}\;\sym{sk_2} \not= \sym{pr}\;\sym{sk_2}
    \end{align*}
    is added to the solver. As a result, the set $E$ is updated to the following set:
    \[
    \{\sym{sk_1}\;\sym{sk_2} = \lambda y.\;\neg\,\sym{sk_1}\;y\;y{,}~
    \sym{sk_1}\;\sym{sk_2}\;\sym{sk_2} \not= \sym{pr}\;\sym{sk_2}\}
    \]
    At this point, the quantifier-free solver derives a contradiction.

    In this example, our strategy finds the required instantiation, whereas MBQI
    does not make progress and the solver returns ``{unknown}.'' \hfill\rule{0.7em}{0.7em}
\end{exa}

\begin{exa}                     Let $\sym{a}, \sym{b} : \ty{Int}$, let
    $\sym{p} : \ty{Int} \to \ty{Bool}$, and let
    $\sym{f} : \ty{Int} \to \ty{Int} \to
    \ty{Int}$. Let $F$ be the input formula
    \[
        (\forall y.\>\sym{p}\;(y\;\sym{a}\;\sym{b})) \land \neg\,\sym{p}\;(\sym{f}\;\sym{a}\;(\sym{h}\;\sym{b}))
    \] 
    where $y: \ty{Int} \to \ty{Int} \to \ty{Int}$ and $\sym{h}$ is an
    uninterpreted function symbol of type $\ty{Int} \to \ty{Int}$. The solver finds $L =
    \{\forall y.\>\sym{p}\;(y\;\sym{a}\;\sym{b}),
    \neg\,\sym{p}\;(\sym{f}\;\sym{a}\;(\sym{h}\;\sym{b}))\}$, and $L$ is partitioned into
    the following sets:
    \[
    \begin{gathered}
        E = \{\neg\,\sym{p}\;(\sym{f}\;\sym{a}\;(\sym{h}\;\sym{b}))\}\qquad
        Q_\mathrm{p} = \{\forall y.\>\sym{p}\;(y\;\sym{a}\;\sym{b})\}\qquad
        Q_\mathrm{n} = \emptyset
    \end{gathered}
    \]
        MBQI generates substitutions such as $\{y \mapsto \lambda x,z.\; t\}$,
    where $t$ is a ground term. As a result, the solver does not terminate.
        By contrast, MBQI-Enum adds the substitution generated by MBQI, $\{y \mapsto
    \lambda x,z.\; t\}$, to the set $\mathrm{\Sigma}$ and proceeds to postprocess
    it. Our strategy first constructs a grammar for $y$ using the
    symbols from $q$. The set of symbols used is $S = \{\sym{p}, \sym{f},
    \sym{a}, \sym{b}, \sym{h}\}$. The grammar is
        \begin{align*} 
        g_0 & ::= \lambda x,z.\; g_1 \\
        g_1 & ::= x \mid z \mid \sym{a} \mid \sym{b} \mid 0 \mid 1 \mid g_1 + g_1 \mid g_1 - g_1 \mid \sym{h}\;g_1 \mid \sym{f}\;g_1\;g_1
    \end{align*}

    MBQI-Enum generates the substitution $\sigma = \{y \mapsto \lambda
    x,z.\;\sym{f}\;x\;(\sym{h}\;z)\}$. The instantiation lemma
    $(\forall y.\>\sym{p}\;(y\;\sym{a}\;\sym{b})) \Longrightarrow
    \sym{p}\;(\sym{f}\;\sym{a}\;(\sym{h}\;\sym{b}))$ is added to $F$. 
        The updated set $L$ is now partitioned into
    \[
        E = \{\neg\,\sym{p}\;(\sym{f}\;\sym{a}\;(\sym{h}\;\sym{b})),\; \sym{p}\;(\sym{f}\;\sym{a}\;(\sym{h}\;\sym{b}))\}
        \qquad
        Q_\mathrm{p} = \{\forall y.\>\sym{p}\;(y\;\sym{a}\;\sym{b})\} \qquad
        Q_\mathrm{n} = \emptyset
    \]
        At this point, the quantifier-free solver derives a contradiction.
    
    In this example, our strategy finds the required instantiation, whereas
    MBQI would run forever: It keeps generating substitutions that never lead
    to a contradiction, diverging rather than giving up.
\hfill\rule{0.7em}{0.7em}
\end{exa}

\begin{exa}     \label{ex:partial}
                    Let $\sym{a} : \ty{Int}$, let $\sym{p} : \ty{Int} \to \ty{Bool}$, let
    $\sym{f} : \ty{Int} \to \ty{Int} \to \ty{Int}$, and let
    $\sym{k} : (\ty{Int} \to \ty{Int}) \to \ty{Int}$. Let $F$ be the input
    formula
    \[
        (\forall y.\>\neg\,\sym{p}\;(y\;\sym{a})) \land \sym{p}\;(\sym{k}\;(\sym{f}\;\sym{a}))
    \]
    where $y: \ty{Int} \to \ty{Int}$. The solver finds $L =
    \{\forall y.\>\neg\,\sym{p}\;(y\;\sym{a}),
    \sym{p}\;(\sym{k}\;(\sym{f}\;\sym{a}))\}$, and $L$ is partitioned into
    the following sets:
    \[
    \begin{gathered}
        E = \{\sym{p}\;(\sym{k}\;(\sym{f}\;\sym{a}))\}\qquad
        Q_\mathrm{p} = \{\forall y.\>\neg\,\sym{p}\;(y\;\sym{a})\}\qquad
        Q_\mathrm{n} = \emptyset
    \end{gathered}
    \]
        MBQI generates substitutions such as $\{y \mapsto \lambda x.\;
    \mathrm{ite}(x = 0, 1, 0)\}$ and $\{y \mapsto \lambda x.\;
    \mathrm{ite}(x = 0, -1, 0)\}$, whose terms are built from integer values
    only. As a result, the solver does not terminate.
        By contrast, MBQI-Enum constructs a grammar for $y$. The set of symbols
    used is $S = \{\sym{a}, \sym{p}, \sym{f}, \sym{k}\}$. With partial
    application, the grammar is
        \begin{align*}
        g_0 & ::= \lambda x.\; g_1 \\
        g_1 & ::= x \mid \sym{a} \mid 0 \mid 1 \mid g_1 + g_1 \mid g_1 - g_1 \mid \sym{f}\;g_1\;g_1 \mid \sym{k}\;g_2 \\
        g_2 & ::= \sym{f}\;g_1
    \end{align*}
        The nonterminal $g_2$ generates terms of type $\ty{Int} \to \ty{Int}$. No
    symbol in $S$ has this type. Hence, without the production
    $g_2 ::= \sym{f}\;g_1$, which partially applies $\sym{f}$, the nonterminal
    $g_2$ would generate only a default term such as $\lambda z.\;0$, and the
    term $\sym{k}\;(\sym{f}\;x)$ could not be generated.

    After a few rounds, MBQI-Enum generates the substitution $\sigma = \{y
    \mapsto \lambda x.\;\sym{k}\;(\sym{f}\;x)\}$. The instantiation lemma
    $(\forall y.\>\neg\,\sym{p}\;(y\;\sym{a})) \Longrightarrow
    \neg\,\sym{p}\;(\sym{k}\;(\sym{f}\;\sym{a}))$ is added to $F$. At this
    point, the quantifier-free solver derives a contradiction.

    In this example, partial application is essential. Without it, the
    grammar cannot generate the required instantiation.
\hfill\rule{0.7em}{0.7em}
\end{exa}

\section{Implementation and Heuristics}

We implemented MBQI-Enum as an extension of cvc5's implementation of MBQI. The
strategy is invoked after the current MBQI strategy returns a candidate
instantiation (line 3 of Algorithm~\ref{insts_mbqi_enum}).

For each variable, our strategy chooses a grammar (line 9) and initializes a
term enumeration data structure. Since the choice of the grammar is fixed over
the course of solving, the grammar is constructed only once. Our implementation
uses the utility for fast SyGuS enumeration described by Reynolds et al.\
\cite{DBLP:conf/cav/ReynoldsBNBT19} as a black box. Since the grammar for each
variable is fixed, we can cache the enumeration and invoke this utility only on
line 11 of Algorithm~\ref{insts_mbqi_enum}, when $j$ is larger than the
number of terms we have generated on a previous run, where we notice that a term
that was skipped in a previous call to this method may be incorporated into
instantiations on later calls.
In the implementation, variables whose type is an uninterpreted sort are not
enumerated; they keep the term provided by MBQI, which also replaces them in the
terms enumerated for the other variables.

On line 15 of Algorithm~\ref{insts_mbqi_enum}, we use cvc5's ability to
call a copy of itself as a subsolver. As an optimization, this satisfiability
check can be avoided if the query to check simplifies to ``true'' or ``false.''

To make the strategy more robust and efficient, we implement several heuristics.
For the subsolver checks of $\neg \phi\sigma'$, we impose a timeout on each
nested query.
A timeout of $0$ disables the limit.
We also provide an option
that completely prohibits nested MBQI calls, avoiding the potential
nontermination that can arise when a subsolver invocation itself triggers
further instantiation rounds. The goal is to ensure that the enumeration
proceeds efficiently without being blocked by problematic or expensive subsolver
queries.

Our implementation also uses a guess-and-test loop with a progress-aware
cache. Candidate substitutions for each quantified variable are enumerated
iteratively from the SyGuS grammar. Each candidate is tested by substituting it
into the formula to check for satisfiability. To avoid redundant work, the
solver maintains a cache of previously tried instantiations, ensuring that no
instantiation is added more than once. If a candidate successfully refutes the
quantified formula (i.e., the negation of the body is satisfiable under the
candidate), enumeration can stop immediately, which substantially improves
efficiency in practice.

Finally, the strategy guarantees complete instantiations of all quantified
formulas. For formulas with multiple variables, once all but the last variable
have been assigned consistent candidates, the remaining variable is always
instantiated with a term that is compatible with the chosen candidates. This
ensures that no variable is left unassigned.

\section{Evaluation}

We extensively evaluated our cvc5 implementation of MBQI-Enum on both first-
and higher-order benchmarks.

\subsection{Setup}

As the base configuration, we use the setup that we found to be the most
successful in a preliminary evaluation:\ MBQI-Enum with the options
$\mathit{syms\_local}$, $\mathit{syms\_global}$, and $\mathit{ext\_vars}$
enabled by default, together with support for partial application. We denote
this configuration by cvc5[M]. It uses cvc5's default timeout of 500\,ms for
nested subsolver queries.

\looseness=-1
We first compare the performance of the base configuration with existing
instantiation techniques:\ cvc5[e], which uses enumerative
instantiation~\cite{enum}; cvc5[s], which uses SyQI~\cite{syqi}; cvc5[c], which
uses counterexample-guided instantiation~\cite{cegqi}; and cvc5[m], which uses
MBQI~\cite{10.1007/978-3-642-02658-4_25}.
For higher-order problems, we also include the state-of-the-art provers
Vampire~\cite{vampire}, Zipperposition~\cite{vukmirovic-et-al-2022}, and
Satallax~\cite{satallax}. Vampire was run in portfolio mode;
Zipperposition was run in its so-called ``best'' mode, since it does not include a portfolio;
Satallax was run with a mode schedule.
For first-order problems, we compare the base configuration on first-order benchmarks with three
state-of-the-art SMT solvers: Z3~\cite{z3}, the only SMT solver
besides cvc5 that supports all the logics supported by our implementation;
Bitwuzla~\cite{bitwuzla}, which supports only logics without arithmetic; and
Boolector~\cite{boolector}, which implements the most closely related approach to ours, counterexample-guided
model synthesis~\cite{tacas2017}, but is limited to the theory of bit vectors.

We also consider variations of the base configuration.
First, we evaluate cvc5[M] with two
timeout variants for nested subsolver queries:\ cvc5[M$+$t0] and
cvc5[M$+$t100], which set the per-check timeout to 0 and 100
milliseconds, respectively, where 0 means no limit. Second, we evaluate the effect of disabling
individual grammar options: cvc5[M$-$x] disables $\mathit{ext\_vars}$,
cvc5[M$-$l] disables $\mathit{syms\_local}$, and cvc5[M$-$g] disables
$\mathit{syms\_global}$.

We used cvc5~1.4.3.dev, Vampire~5.1.2, Zipperposition~2.1, Satallax~3.4,
Z3~5.5.0, Bitwuzla~0.11.1, and Boolector~3.2.4.
All experiments used a CPU time limit of 60 seconds per benchmark
(wall-clock time for Vampire, whose portfolio mode starts several processes),
with 128 benchmarks run in parallel, and were
conducted on a server equipped with a dual-socket AMD EPYC 9965 system
(384 cores, 768 threads) running at 2.25--3.70~GHz with 3~TiB of DDR5 ECC
RAM, running Debian GNU/Linux~13 (kernel 7.3.4+deb13-amd64).

\subsection{Higher-Order Problems}

Given the above setup,
the higher-order part of the experiments was carried out on monomorphic
higher-order problems (TH0) from version 10.0.0 of the TPTP
library. The benchmark set consists of 4013 problems.
From the 4041 TH0 problems in the TPTP, we excluded 28 benchmarks that one or
more systems could not parse (e.g., because of the use of arithmetic).

\begin{table}[t]
    \centering
    \footnotesize
        \begin{tabular}{@{}l@{\kern1em}c@{\kern1em}c@{\kern1em}c@{\kern1em}c@{\kern1em}c@{\kern1em}c@{\kern1em}c@{\kern1em}c@{\kern1em}c@{}}
            \toprule
            & Vampire & Zipperposition & Satallax & cvc5[e] & cvc5[s] & cvc5[m] & cvc5[M] \\
            \midrule
            Satisfiable     & \pttt4        & \pttt0        & \pt\B{197}    & \ptt83        & \ptt89        & \pt188        & \pt195 \\
            Unsatisfiable   & \B{2781}      & 1914          & 2258          & 2167          & 1781          & 2119          & 2207 \\
            \midrule
            Total           & \B{2785}      & 1914          & 2455          & 2250          & 1870          & 2307          & 2402 \\
            \midrule
            Unknown         & \pttt0        & \pttt2        & \ptt13        & \pt477        & \ptt15        & \pt169        & \ptt74 \\
            Timeouts        & 1228          & 2097          & 1545          & 1286          & 2128          & 1537          & 1537 \\
            \bottomrule
        \end{tabular}
    \caption{MBQI-Enum vs.\ other strategies and provers on TPTP TH0 benchmarks}

    \label{tab:th0_external}
\end{table}

The results are summarized in Table~\ref{tab:th0_external}. In this and the
following tables, bold indicates the most successful system. Notably, our
approach achieves the highest total count of solved benchmarks among the cvc5
strategies and outperforms Zipperposition overall. It solves 574
fewer unsatisfiable problems than Vampire and 53 fewer total problems than
Satallax. Our strategy's advantage over Zipperposition likely stems from using
Zipperposition's ``best'' mode instead of a portfolio. Remarkably, our strategy
manages to solve 195 satisfiable problems, whereas Vampire solves only 4 and
Zipperposition none.

Although our approach is based on both MBQI and SyQI, it is considerably
stronger than either of those techniques.
Specifically, compared with MBQI, which
was until now the most successful strategy in cvc5, MBQI-Enum solves
95 more problems with only 11 losses;
compared with SyQI, our strategy
solves 532 more problems with only 17 losses.

\subsection{First-Order Problems} 
The experiments on first-order problems were conducted on the SMT-LIB
benchmarks from August 2025, focusing on logics that support
quantifiers. We included logics involving theories such as
floating-point arithmetic, linear and nonlinear arithmetic, and bit vectors.
Overall, we consider the logics BV (bit vectors), FP (floating-point arithmetic),
LIA (linear integer arithmetic), LRA (linear real arithmetic), NIA (nonlinear
integer arithmetic), NRA (nonlinear real arithmetic), and their combinations:\
BVFP, BVFPLRA, and FPLRA. We also incorporate ABV (arrays and bit vectors)
and UFBV (uninterpreted functions with bit vectors). In total, our benchmark set
consists of \num{21725} problems.

\begin{table}[t]
    \centering
    \resizebox{\linewidth}{!}{        \begin{tabular}{lccccccccccccccccc}
        \toprule
        \multirow{2}{*}{Library} & \multicolumn{2}{c}{Boolector} & \multicolumn{2}{c}{Bitwuzla} & \multicolumn{2}{c}{Z3} & \multicolumn{2}{c}{cvc5[e]} & \multicolumn{2}{c}{cvc5[s]} & \multicolumn{2}{c}{cvc5[c]} & \multicolumn{2}{c}{cvc5[m]} & \multicolumn{2}{c}{cvc5[M]} \\
        \cmidrule(lr){2-3} \cmidrule(lr){4-5} \cmidrule(lr){6-7} \cmidrule(lr){8-9} \cmidrule(lr){10-11} \cmidrule(lr){12-13} \cmidrule(lr){14-15} \cmidrule(lr){16-17}
        & SAT & UNSAT & SAT & UNSAT & SAT & UNSAT & SAT & UNSAT & SAT & UNSAT & SAT & UNSAT & SAT & UNSAT & SAT & UNSAT \\
        \midrule
        BV          & \ptt577          & \pt4967          & \ptt\B{645}      & \pt\B{5322}      & \ptt567          & \pt5042          & \ptt202          & \pt4830          & \ptt305          & \pt4890          & \ptt437          & \pt5184          & \ptt590          & \pt4809          & \ptt580          & \pt5094 \\
        \midrule
        \multicolumn{1}{l}{SAT$+$UNSAT} & \multicolumn{2}{c}{5544} & \multicolumn{2}{c}{\B{5967}} & \multicolumn{2}{c}{5609} & \multicolumn{2}{c}{5032} & \multicolumn{2}{c}{5195} & \multicolumn{2}{c}{5621} & \multicolumn{2}{c}{5399} & \multicolumn{2}{c}{5674} \\
        \midrule
        ABV         &                  &                  & \pt\B{3233}      & \ptt245          & \pt2764          & \ptt315          & \pttt27          & \ptt\B{946}      & \ptt521          & \ptt200          & \pttt22          & \pttt91          & \ptt584          & \pttt87          & \pt1869          & \ptt469 \\
        ABVFP       &                  &                  & \pttt42          & \ptttt1          & \pttt\B{44}      & \ptttt2          & \pttt10          & \ptttt\B{3}      & \pttt15          & \ptttt0          & \pttt13          & \ptttt0          & \pttt31          & \ptttt0          & \pttt36          & \ptttt2 \\
        ABVFPLRA    &                  &                  & \pttt49          & \ptttt2          & \pttt\B{72}      & \ptttt2          & \pttt14          & \ptttt\B{4}      & \pttt17          & \ptttt1          & \pttt18          & \ptttt2          & \pttt42          & \ptttt2          & \pttt46          & \ptttt2 \\
        BVFP        &                  &                  & \ptt173          & \pttt\B{12}      & \ptt160          & \pttt10          & \pttt26          & \pttt\B{12}      & \ptt102          & \ptttt1          & \ptt106          & \ptttt0          & \ptt167          & \ptttt2          & \ptt\B{187}      & \pttt\B{12} \\
        BVFPLRA     &                  &                  & \ptt\B{226}      & \pttt24          & \ptt204          & \pttt15          & \pttt80          & \pttt\B{25}      & \ptt122          & \pttt\B{25}      & \ptt109          & \pttt24          & \ptt214          & \pttt24          & \ptt217          & \pttt\B{25} \\
        FP          &                  &                  & \ptt\B{164}      & \pt2190          & \ptttt7          & \pt1842          & \ptt102          & \pt1587          & \pttt99          & \pt2041          & \ptt102          & \pt2003          & \ptt102          & \pt1928          & \ptt104          & \pt\B{2204} \\
        FPLRA       &                  &                  & \pttt\B{37}      & \ptttt0          & \pttt24          & \ptttt0          & \pttt20          & \ptttt0          & \pttt23          & \ptttt0          & \pttt22          & \ptttt0          & \pttt\B{37}      & \ptttt0          & \pttt34          & \ptttt\B{4} \\
        UFBV        &                  &                  & \pttt18          & \ptt\B{120}      & \pttt\B{39}      & \ptt102          & \ptttt8          & \ptt104          & \ptttt9          & \ptt105          & \ptttt8          & \pttt52          & \pttt25          & \pttt88          & \pttt18          & \pttt98 \\
        \midrule
        Subtotal    &                  &                  & \pt\B{3942}      & \pt2594          & \pt3314          & \pt2288          & \ptt287          & \pt2681          & \ptt908          & \pt2373          & \ptt400          & \pt2172          & \pt1202          & \pt2131          & \pt2511          & \pt\B{2816} \\
        \midrule
        \multicolumn{1}{l}{SAT$+$UNSAT} & & & \multicolumn{2}{c}{\B{6536}} & \multicolumn{2}{c}{5602} & \multicolumn{2}{c}{2968} & \multicolumn{2}{c}{3281} & \multicolumn{2}{c}{2572} & \multicolumn{2}{c}{3333} & \multicolumn{2}{c}{5327} \\
        \midrule
        LIA         &                  &                  &                  &                  & \ptt\B{166}      & \ptt\B{266}      & \pttt12          & \ptt170          & \ptt150          & \ptt236          & \ptt151          & \ptt\B{266}      & \ptt150          & \ptt167          & \ptt147          & \ptt248 \\
        LRA         &                  &                  &                  &                  & \ptt\B{762}      & \pt\B{1408}      & \ptt468          & \pt1116          & \ptt476          & \pt1123          & \ptt597          & \pt1282          & \ptt538          & \pt1142          & \ptt548          & \pt1139 \\
        NIA         &                  &                  &                  &                  & \pttt74          & \ptt\B{146}      & \pttt16          & \pttt23          & \pttt49          & \pttt46          & \pttt64          & \ptt144          & \pttt66          & \pttt46          & \pttt\B{79}      & \pttt91 \\
        NRA         &                  &                  &                  &                  & \ptttt\B{3}      & \pt\B{3810}      & \ptttt1          & \pt3796          & \ptttt1          & \pt3783          & \ptttt1          & \pt3798          & \ptttt\B{3}      & \pt3713          & \ptttt\B{3}      & \pt3800 \\
        \midrule
        Subtotal    &                  &                  &                  &                  & \pt\B{1005}      & \pt\B{5630}      & \ptt497          & \pt5105          & \ptt676          & \pt5188          & \ptt813          & \pt5490          & \ptt757          & \pt5068          & \ptt777          & \pt5278 \\
        \midrule
        \multicolumn{2}{l}{Total SAT$+$UNSAT} & & & & \multicolumn{2}{c}{\B{17\,846}} & \multicolumn{2}{c}{\num{13602}} & \multicolumn{2}{c}{\num{14340}} & \multicolumn{2}{c}{\num{14496}} & \multicolumn{2}{c}{\num{14557}} & \multicolumn{2}{c}{\num{17056}} \\
        \bottomrule
        \end{tabular}}
    \caption{MBQI-Enum vs.\ other techniques and solvers on SMT-LIB benchmarks}
    \label{tab:smtlib_sat_unsat_results}
\end{table}

The results, summarized in Table~\ref{tab:smtlib_sat_unsat_results}, show that
our approach performs remarkably well against all other cvc5 configurations, as
well as against Boolector, across the SMT
logics considered here. It achieves the
second-highest total count of benchmarks solved, after Z3.
Our strategy solves the most satisfiable problems in BVFP
and NIA and achieves the highest number of unsatisfiable benchmarks solved in FP
and FPLRA.

For the evaluated SMT theories, our strategy is a clear improvement over previous
instantiation strategies. When compared with MBQI, it successfully solves an
additional 2499 problems across all logics. 
Our strategy also substantially outperforms enumerative instantiation and SyQI
across most benchmark categories. Both of these strategies share an enumerative nature. The
former relies on evolving ground terms within the current context, while the
latter employs a fixed grammar derived from the initial set of terms. Overall,
enumerative instantiation and SyQI solve more unsatisfiable benchmarks than
MBQI, but they underperform on satisfiable benchmarks. This highlights the need
for a hybrid approach that
combines model-based and enumerative techniques. Our strategy incorporates the
enumerative aspects of SyQI while enhancing the model-based features of MBQI to
generate instantiations. This is likely why it outperforms both SyQI and MBQI.
Our strategy also matches or outperforms counterexample-guided
instantiation in most logics. However, in logics such as LRA,
counterexample-guided instantiation is expected to perform better due to its
specialized handling of such theories.

Compared with Boolector, 
our strategy solves 130 more benchmarks overall.
Compared with Bitwuzla and Z3, our approach performs very well across various
logics, often closely matching or even surpassing both competitors. Overall, our
strategy solves 1502 fewer benchmarks than Bitwuzla on the benchmark categories
it supports and 790 fewer than Z3 in total.
Z3's higher success rate for real arithmetic is likely attributable to its
well-established instantiation strategies for this theory.

In summary, our approach is highly effective on first-order SMT-LIB
benchmarks, solving the highest number of benchmarks among the cvc5
configurations. With
refinements tailored to specific logics, we suspect that its performance could
be improved further.

\subsection{Subsolver Timeouts}

We compare the base configuration cvc5[M] with two variants that set
different per-check timeouts for the nested subsolver queries:
cvc5[M$+$t0] and cvc5[M$+$t100] (timeouts of 0 and
100\,ms, respectively).
Tables~\ref{tab:th0_internal} and~\ref{tab:smtlib_sat_unsat_results_internal}
show the results for higher-order and first-order problems.

\begin{table}[t]
    \centering
        \begin{tabular}{@{}l@{\kern1em}c@{\kern1em}c@{\kern1em}c@{}}
            \toprule
            & cvc5[M] & cvc5[M$+$t0] & cvc5[M$+$t100] \\
            \midrule
            Satisfiable     & \pt\B{195}    & \pt\B{195}    & \pt\B{195} \\
            Unsatisfiable   & \B{2207}      & 2205          & \B{2207} \\
            \midrule
            Total           & \B{2402}      & 2400          & \B{2402} \\
            \midrule
            Unknown         & \ptt74        & \ptt23        & \ptt77 \\
            Timeouts        & 1537          & 1590          & 1534 \\
            \bottomrule
        \end{tabular}
    \caption{Subsolver timeout configurations on TPTP TH0 benchmarks}
    \label{tab:th0_internal}
\end{table}

\begin{table}[t]
    \centering
    \begin{tabular}{lccccccccccccc}
    \toprule
    \multirow{2}{*}{Library} & \multicolumn{2}{c}{cvc5[M]} & \multicolumn{2}{c}{cvc5[M$+$t0]} & \multicolumn{2}{c}{cvc5[M$+$t100]} \\
    \cmidrule(lr){2-3} \cmidrule(lr){4-5} \cmidrule(lr){6-7}
     & SAT & UNSAT & SAT & UNSAT & SAT & UNSAT \\
    \midrule
    ABV         & \pt\B{1869}      & \ptt\B{469}      & \pt\B{1869}      & \ptt\B{469}      & \pt\B{1869}      & \ptt\B{469} \\
    ABVFP       & \pttt\B{36}      & \ptttt\B{2}      & \pttt\B{36}      & \ptttt\B{2}      & \pttt\B{36}      & \ptttt\B{2} \\
    ABVFPLRA    & \pttt\B{46}      & \ptttt\B{2}      & \pttt\B{46}      & \ptttt\B{2}      & \pttt\B{46}      & \ptttt\B{2} \\
    BV          & \ptt580          & \pt5094          & \ptt\B{590}      & \pt\B{5096}      & \ptt567          & \pt\B{5096} \\
    BVFP        & \ptt\B{187}      & \pttt\B{12}      & \ptt\B{187}      & \pttt\B{12}      & \ptt185          & \pttt\B{12} \\
    BVFPLRA     & \ptt217          & \pttt\B{25}      & \ptt\B{231}      & \pttt\B{25}      & \ptt192          & \pttt\B{25} \\
    FP          & \ptt\B{104}      & \pt2204          & \ptt\B{104}      & \pt2204          & \ptt102          & \pt\B{2208} \\
    FPLRA       & \pttt\B{34}      & \ptttt\B{4}      & \pttt\B{34}      & \ptttt\B{4}      & \pttt28          & \ptttt\B{4} \\
    LIA         & \ptt\B{147}      & \ptt\B{248}      & \ptt\B{147}      & \ptt\B{248}      & \ptt\B{147}      & \ptt\B{248} \\
    LRA         & \ptt548          & \pt1139          & \ptt\B{555}      & \pt1138          & \ptt540          & \pt\B{1142} \\
    NIA         & \pttt\B{79}      & \pttt\B{91}      & \pttt\B{79}      & \pttt\B{91}      & \pttt\B{79}      & \pttt\B{91} \\
    NRA         & \ptttt\B{3}      & \pt\B{3800}      & \ptttt\B{3}      & \pt\B{3800}      & \ptttt\B{3}      & \pt\B{3800} \\
    UFBV        & \pttt\B{18}      & \pttt\B{98}      & \pttt\B{18}      & \pttt\B{98}      & \pttt\B{18}      & \pttt\B{98} \\
    \midrule
    Total       & \pt3868          & \num{13188}      & \pt\B{3899}      & \num{13189}      & \pt3812          & \B{13\,197} \\
    \bottomrule
    \end{tabular}
    \caption{Subsolver timeout configurations in SMT-LIB benchmarks}
    \label{tab:smtlib_sat_unsat_results_internal}
\end{table}

Table~\ref{tab:th0_internal} shows the results on higher-order benchmarks.
cvc5[M] and cvc5[M$+$t100] perform best overall.
All three configurations solve the same number of satisfiable problems;
differences arise only on unsatisfiable ones.

Table~\ref{tab:smtlib_sat_unsat_results_internal} shows the results on
first-order benchmarks.
cvc5[M$+$t0] solves marginally more problems overall, mainly satisfiable
instances.
The differences across configurations are small, and the default timeout remains
competitive, making it a safe default when the benchmark type is not known
in advance.

\subsection{Options}

We evaluate the effect of disabling individual options from the base
configuration cvc5[M] on higher-order and first-order problems.
Tables~\ref{tab:th0_options} and~\ref{tab:smtlib_options} show the results.

\begin{table}[t]
    \centering
        \begin{tabular}{@{}l@{\kern1em}c@{\kern1em}c@{\kern1em}c@{\kern1em}c@{}}
            \toprule
            & cvc5[M] & cvc5[M$-$x] & cvc5[M$-$l] & cvc5[M$-$g] \\
            \midrule
            Satisfiable     & \pt195        & \pt194        & \pt195        & \pt\B{196} \\
            Unsatisfiable   & \B{2207}      & 2202          & \B{2207}      & 2200 \\
            \midrule
            Total           & \B{2402}      & 2396          & \B{2402}      & 2396 \\
            \midrule
            Unknown         & \ptt74        & \ptt74        & \ptt73        & \ptt85 \\
            Timeouts        & 1537          & 1543          & 1538          & 1532 \\
            \bottomrule
        \end{tabular}
    \caption{Option comparison for TPTP TH0 benchmarks}
    \label{tab:th0_options}
\end{table}

\begin{table}[t]
    \centering
    \resizebox{\linewidth}{!}{    \begin{tabular}{lccccccccc}
    \toprule
    \multirow{2}{*}{Library} & \multicolumn{2}{c}{cvc5[M]} & \multicolumn{2}{c}{cvc5[M$-$x]} & \multicolumn{2}{c}{cvc5[M$-$l]} & \multicolumn{2}{c}{cvc5[M$-$g]} \\
    \cmidrule(lr){2-3} \cmidrule(lr){4-5} \cmidrule(lr){6-7} \cmidrule(lr){8-9}
     & SAT & UNSAT & SAT & UNSAT & SAT & UNSAT & SAT & UNSAT \\
    \midrule
    ABV         & \pt1869          & \ptt469          & \pt1870          & \ptt469          & \pt\B{1900}      & \ptt\B{479}      & \pt1813          & \ptt406 \\
    ABVFP       & \pttt36          & \ptttt2          & \pttt36          & \ptttt2          & \pttt\B{39}      & \ptttt\B{3}      & \pttt37          & \ptttt0 \\
    ABVFPLRA    & \pttt46          & \ptttt\B{2}      & \pttt46          & \ptttt\B{2}      & \pttt45          & \ptttt\B{2}      & \pttt\B{52}      & \ptttt\B{2} \\
    BV          & \ptt\B{580}      & \pt5094          & \ptt\B{580}      & \pt5096          & \ptt579          & \pt\B{5114}      & \ptt577          & \pt5085 \\
    BVFP        & \ptt\B{187}      & \pttt\B{12}      & \ptt\B{187}      & \pttt\B{12}      & \ptt\B{187}      & \ptttt9          & \ptt169          & \ptttt5 \\
    BVFPLRA     & \ptt217          & \pttt\B{25}      & \ptt\B{219}      & \pttt\B{25}      & \ptt216          & \pttt\B{25}      & \ptt217          & \pttt\B{25} \\
    FP          & \ptt104          & \pt2204          & \ptt104          & \pt2205          & \ptt104          & \pt2210          & \ptt\B{105}      & \pt\B{2216} \\
    FPLRA       & \pttt34          & \ptttt\B{4}      & \pttt34          & \ptttt\B{4}      & \pttt34          & \ptttt\B{4}      & \pttt\B{36}      & \ptttt0 \\
    LIA         & \ptt147          & \ptt248          & \ptt147          & \ptt248          & \ptt\B{149}      & \ptt\B{249}      & \ptt\B{149}      & \ptt239 \\
    LRA         & \ptt548          & \pt\B{1139}      & \ptt547          & \pt\B{1139}      & \ptt545          & \pt1137          & \ptt\B{549}      & \pt1138 \\
    NIA         & \pttt79          & \pttt\B{91}      & \pttt79          & \pttt\B{91}      & \pttt\B{80}      & \pttt\B{91}      & \pttt79          & \pttt68 \\
    NRA         & \ptttt\B{3}      & \pt3800          & \ptttt\B{3}      & \pt3800          & \ptttt\B{3}      & \pt3791          & \ptttt\B{3}      & \pt\B{3801} \\
    UFBV        & \pttt18          & \pttt98          & \pttt18          & \pttt98          & \pttt18          & \pttt98          & \pttt\B{22}      & \ptt\B{104} \\
    \midrule
    Total       & \pt3868          & \num{13188}      & \pt3870          & \num{13191}      & \pt\B{3899}      & \B{13\,212}      & \pt3808          & \num{13089} \\
    \bottomrule
    \end{tabular}
    }    \caption{Option comparison for SMT-LIB benchmarks}
    \label{tab:smtlib_options}
\end{table}

Table~\ref{tab:th0_options} shows the results on higher-order benchmarks.
Disabling $\mathit{syms\_global}$ (cvc5[M$-$g]) results in a
loss of 6 problems compared with the base configuration.
Disabling $\mathit{ext\_vars}$ (cvc5[M$-$x]) results in the same reduction,
whereas disabling $\mathit{syms\_local}$ (cvc5[M$-$l]) has no
effect on the total count.

Table~\ref{tab:smtlib_options} shows the results on first-order benchmarks.
Disabling $\mathit{syms\_global}$ (cvc5[M$-$g]) has the largest effect,
with a more pronounced drop of 159 problems.
Disabling $\mathit{ext\_vars}$ (cvc5[M$-$x]) has almost no effect, whereas disabling
$\mathit{syms\_local}$ (cvc5[M$-$l]) improves performance slightly.
Overall, $\mathit{syms\_global}$ is the most important option across both
benchmark sets. 
\section{Related Work}

Mainstream approaches for quantifier instantiation in SMT are centered around E-matching \cite{10.1007/978-3-540-73595-3_13}.
Conflict-based instantiation~\cite{6987613,DBLP:conf/tacas/BarbosaFR17,DBLP:conf/vmcai/HoenickeS21}
can improve the solver's ability to answer ``$\mathcal{T}$-unsatisfiable'' by prioritizing
instantiations that induce quantifier-free conflicts.
As a whole, these techniques are generally incomplete and do not target specific
background theories.
For satisfiable instances,
Ge and de Moura~\cite{10.1007/978-3-642-02658-4_25} introduced MBQI,
which is complete for certain fragments.
Finite model finding~\cite{fmfinst} is a variant of this technique that
targets quantified formulas whose domains are small and finite.
Approaches for quantified formulas in higher-order logic are discussed by Barbosa et al.~\cite{cade2019},
but, in contrast to this work, they are based on (higher-order) E-matching.

Other approaches targeting higher-order logic, notably in Vampire~\cite{vampire} and
Zipperposition~\cite{vukmirovic-et-al-2022}, rely on superposition. Vampire
has been initially extended to support higher-order reasoning using applicative
first-order logic with combinators. Since this
proved insufficient for problems requiring complex unifiers, its superposition
calculus was later enhanced with native $\lambda$-abstractions and
a depth-bounded version of higher-order
unification~\cite{vampire}.
As for Zipperposition, it also uses a superposition calculus that
directly supports higher-order terms. It tackles the challenge of higher-order unification by using techniques
such as pattern unification and heuristics to manage undecidability issues.

Certain background theories admit quantifier elimination. These can be
handled using domain-specific instantiation strategies.
Specifically, efficient and complete instantiation procedures have been
developed for quantified linear arithmetic~\cite{cegqi}
and quantified bit vectors~\cite{DBLP:conf/cav/NiemetzPRBT18}.
These techniques require specific knowledge of the background theory.

Other recent works on quantifier instantiation have pursued enumeration
as a pragmatic means for discovering useful instantiations.
Reynolds et al.~\cite{enum} introduced enumerative
instantiation as an alternative to MBQI, which primarily
focused on first-order logic in the empty theory.
This technique has been further studied in more recent works, where more
advanced selection strategies are used for instantiations, including
those based on machine learning~\cite{DBLP:conf/fmcad/JanotaBFR21,DBLP:conf/smt/JakubuvJPP023,DBLP:conf/lpar/PiepenbrockJUJ24}.

The closest related works to ours are counterexample-guided model
synthesis~\cite{tacas2017} and SyQI~\cite{syqi},
which both focus on enumerative approaches for finding useful instantiations
in rich background logics.
The former was implemented in the Boolector~\cite{boolector} solver;
it was limited to selected
first-order theories and did not support higher-order logic.
The latter work can potentially be used for any theory but does
not exploit MBQI for guiding the instantiation procedure.
Our evaluation shows that our MBQI-Enum strategy generally outperforms SyQI.

\section{Conclusion}

We presented a new strategy, MBQI-Enum, for instantiating quantifiers in SMT
solvers. It extends MBQI with the SyGuS enumerator, thereby augmenting the
number of instantiations considered at every iteration. The main strength of
our strategy is that it combines the fast model-finding capabilities of MBQI
and the diversity of terms considered by SyQI. MBQI generates
very specific instances; by resorting to a grammar, the terms in our
instantiations are more abstract and therefore tend to lead to more useful
instances. We implemented the strategy in cvc5 and found that it helps solve
many first- and higher-order problems from SMT-LIB and TPTP for which cvc5
previously either timed out or gave up early.

Several aspects of MBQI-Enum present opportunities for future work. First,
we could improve performance by making the subsolver checks incremental, rather
than starting a fresh copy of cvc5 for each candidate.
Moreover, although our instantiation
technique is designed to be generic, we could tailor it to individual SMT
logics. Finally, we could develop more sophisticated instantiation strategies
for higher-order logic. By designing methods that can more intelligently
navigate the space of enumerated terms, we should be able to improve the
solver's ability to solve complex higher-order problems.

\paragraph{\upshape\bfseries Acknowledgments.}
We thank the anonymous reviewers for their helpful comments.
We also thank Pascal Fontaine, Aina Niemetz, and Mark Summerfield, who provided
many comments on drafts.

This research was cofunded by the European Union (ERC, Nekoka, 101083038).
Views and opinions expressed are, however, those of the authors only and do not
necessarily reflect those of the European Union or the European Research
Council. Neither the European Union nor the granting authority can be held
responsible for them.

\bibliographystyle{alphaurl}
\bibliography{bibliography}
\end{document}